\documentclass[
aps,
prl,
preprint,
nolongbibliography,
superscriptaddress]{revtex4-2}

\usepackage{amsmath}
\usepackage{bm}
\usepackage{graphicx}
\usepackage{xcolor}

\newcommand{\coauthorrev}[1]{#1}

\makeatletter
\renewcommand{\paragraph}{%
  \@startsection
    {paragraph}%
    {4}%
    {\parindent}%
    {0.8ex plus 0.2ex minus 0.1ex}%
    {-1em}%
    {\normalfont\normalsize\bfseries}%
}
\makeatother

\begin{document}

\preprint{LLNL-JRNL-2024108}

\title{An Attracting Slow Manifold Organizes Edge-Plasma Dynamics}


\author{M. Zhao}
\email[]{zhao17@llnl.gov}
\affiliation{Lawrence Livermore National Laboratory, 7000 East Avenue, Livermore, CA 94550, USA}


\author{X. Xu}
\affiliation{Lawrence Livermore National Laboratory, 7000 East Avenue, Livermore, CA 94550, USA}

\author{T.D. Rognlien}
\affiliation{Lawrence Livermore National Laboratory, 7000 East Avenue, Livermore, CA 94550, USA}

\author{B. Zhu}
\affiliation{Department of Applied Physics and Applied Mathematics, Columbia University, New York, NY 10027, USA}

\author{B. Dudson}
\affiliation{Lawrence Livermore National Laboratory, 7000 East Avenue, Livermore, CA 94550, USA}

\author{K.B. Kwon}
\affiliation{Oak Ridge Associated Universities, 100 ORAU Way, Oak Ridge, TN 37830, USA}

\author{D. Eldon}
\affiliation{General Atomics, P.O. Box 85608, San Diego, CA 92186, USA}

\author{J. van de Wetering}
\affiliation{Lawrence Livermore National Laboratory, 7000 East Avenue, Livermore, CA 94550, USA}

\date{\today}

\begin{abstract}
\coauthorrev{Two-dimensional edge-plasma transport simulations evolve tens of thousands of coupled variables, yet their actuator-driven responses can be spatially coherent and approximately first order.  From a full configured nonlinear Braginskii-based edge-transport system---not a reduced physical model---we find that this behavior is organized by an inventory-dependent attracting slow manifold.  A single isolated eigenmode dominates: its timescale is the total-particle-inventory relaxation time set by boundary particle loss, and its direction is selected by fast particle-conserving physics.  Gas-puff and input-power switches, together with non-actuator-aligned initial conditions, show rapid attraction to this structure followed by slower motion along it over a finite operating range.  These results provide a mechanistic, quantitatively tested explanation for the low-order edge-plasma response.}
\end{abstract}


\maketitle


\paragraph{Introduction} \coauthorrev{Dynamical systems spanning a wide range of physical timescales can often be described by attracting low-dimensional manifolds: after rapid transients decay, their long-time evolution is governed by a small number of slow coordinates}~\cite{Fenichel1979,Jones1995,Kuehn2015}.  \coauthorrev{A separation of timescales alone, however, neither guarantees such a manifold nor determines its dimension: several particle, momentum, and energy coordinates could remain dynamically independent.}  For realistic, highly nonlinear and high-dimensional systems, these manifolds are rarely available in closed form: such systems often lack a clearly identifiable small parameter from which the manifold geometry could be derived, and connecting their slow rates and directions to the underlying physical processes is generally difficult.  \coauthorrev{Edge-plasma transport in magnetic-fusion devices is an especially stringent test of these ideas because particle, momentum, and energy transport across and along a strong magnetic field span widely separated timescales.  Here we find that, after the fast transients decay, the full edge-plasma state collapses onto an attracting one-dimensional manifold over the finite operating region examined.  At fixed control parameters, we identify total particle inventory as its physical coordinate, net boundary particle loss as the process that sets motion along it, and fast particle-conserving physics as the process that selects its local geometry.}

In the edge region of magnetic-confinement devices, parallel and cross-field transport, atomic and molecular processes, sheath boundary conditions, and plasma--wall recycling interact nonlinearly across multiple timescales to determine plasma exhaust and the transition to detached divertor conditions~\cite{Stangeby2000,Loarte2007,Leonard2018}.  These coupled processes are modeled in state-of-the-art edge-transport codes, including SOLPS-ITER~\cite{Wiesen2015}, EDGE2D-EIRENE~\cite{Harting2011}, UEDGE~\cite{Tom92}, and Hermes-3~\cite{Dudson2024}.  \coauthorrev{Neither the coupled Braginskii-based equations nor their discretization imply a one-dimensional reduction or identify total particle inventory as the coordinate that parameterizes the long-time state at fixed control parameters.}  Yet gas-puff modulation measurements report smooth, approximately linear or first-order-like exhaust responses over the operating ranges examined~\cite{vanberkel2026,derks2026,ceelen2026,schuster2023,winkel2026}, and closed-loop control experiments indicate that related low-order descriptions can support real-time detachment control~\cite{eldon2017,ravensbergen2021,eldon2022,gupta2026,eldon2021nme}.  These observations leave two possibilities: the selected actuators and diagnostics may couple primarily to a single mode even while the unobserved plasma state remains high dimensional, or the full state may be attracted to a genuinely low-dimensional slow structure.  We distinguish these possibilities by analyzing the full dynamical equations and, if such a structure exists, determining its dimension, physical coordinate, timescale, and direction.  We use one realization of this model class, the full configured nonlinear UEDGE model, linearizing its complete Jacobian locally and evolving the same equations at finite amplitude.

We establish four results that together demonstrate an emergent one-dimensional slow manifold in the full nonlinear edge-plasma dynamics and identify the physical processes that create it.  First, a single eigenmode of the full linearized edge-transport Jacobian is isolated from the rest of the spectrum by roughly an order of magnitude and dominates the response to particle-relevant actuators, accounting for more than 90\% of the actuator-driven response.  \coauthorrev{This eigenanalysis is a diagnostic of the emergent state-space organization, not an assumed reduced model.}  Second, \coauthorrev{normalizing the dominant direction by its inventory content identifies it as the local derivative of the full plasma state with respect to total particle inventory $N$}; differentiating the boundary particle-loss terms along this direction then reproduces the Jacobian decay rate to within 0.3\%, without fitting a transient.  The dominant timescale is therefore the relaxation time of the total-particle-inventory balance rather than a local transport or thermal timescale.  Third, removing boundary particle loss from the Jacobian exposes a near-null eigenmode of the remaining fast, particle-conserving operator whose direction nearly coincides with the full dominant eigenvector: fast particle-conserving processes select the manifold's local direction, while boundary particle loss supplies the rate of motion along it.  \coauthorrev{Fourth, finite-amplitude gas-puff and input-power switches, together with fifty trajectories initialized from non-actuator-aligned states and evolved under the full dynamics, show attraction toward a common, curved family $\bm U\simeq\bm{\mathcal F}(N;\bm p)$ over a finite operating range.  These nonlinear tests establish that $N$ parameterizes the long-time state rather than merely correlating with one selected observable: gas-puff switches move predominantly along this family, whereas input-power switches first approach it transversely within approximately 3--10~ms and then relax along it over 70--88~ms in the representative cases examined.}  \coauthorrev{The central advance is therefore the discovery and physical identification of an emergent one-dimensional organization of the full nonlinear state.  More broadly, edge-plasma transport provides an example of how a high-dimensional nonlinear open system can acquire low-dimensional dynamics when fast internal processes conserve an extensive quantity that is relaxed only by slower boundary loss.}

\begin{figure}[t]
 \centering
 \includegraphics[width=0.7\linewidth]{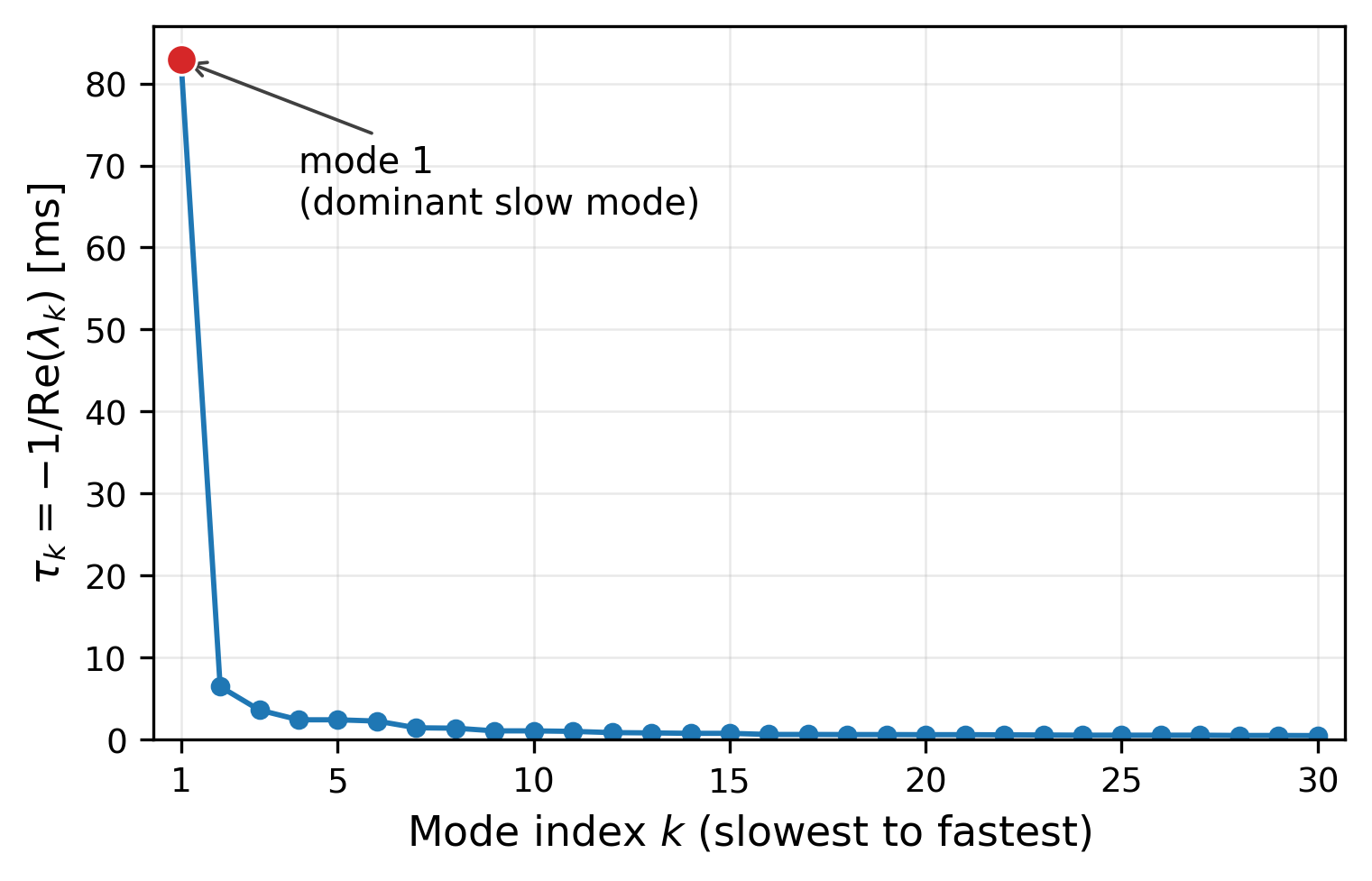}
 \caption{\textbf{An isolated eigenmode sets the dominant timescale.} Mode 1 (red), also referred to as dominant slow mode, is separated from the remaining leading Schur-reduced modes by roughly an order of magnitude.}
 \label{fig:eigenvalues}
\end{figure}

\begin{figure}
 \centering
 \includegraphics[width=0.615\linewidth]{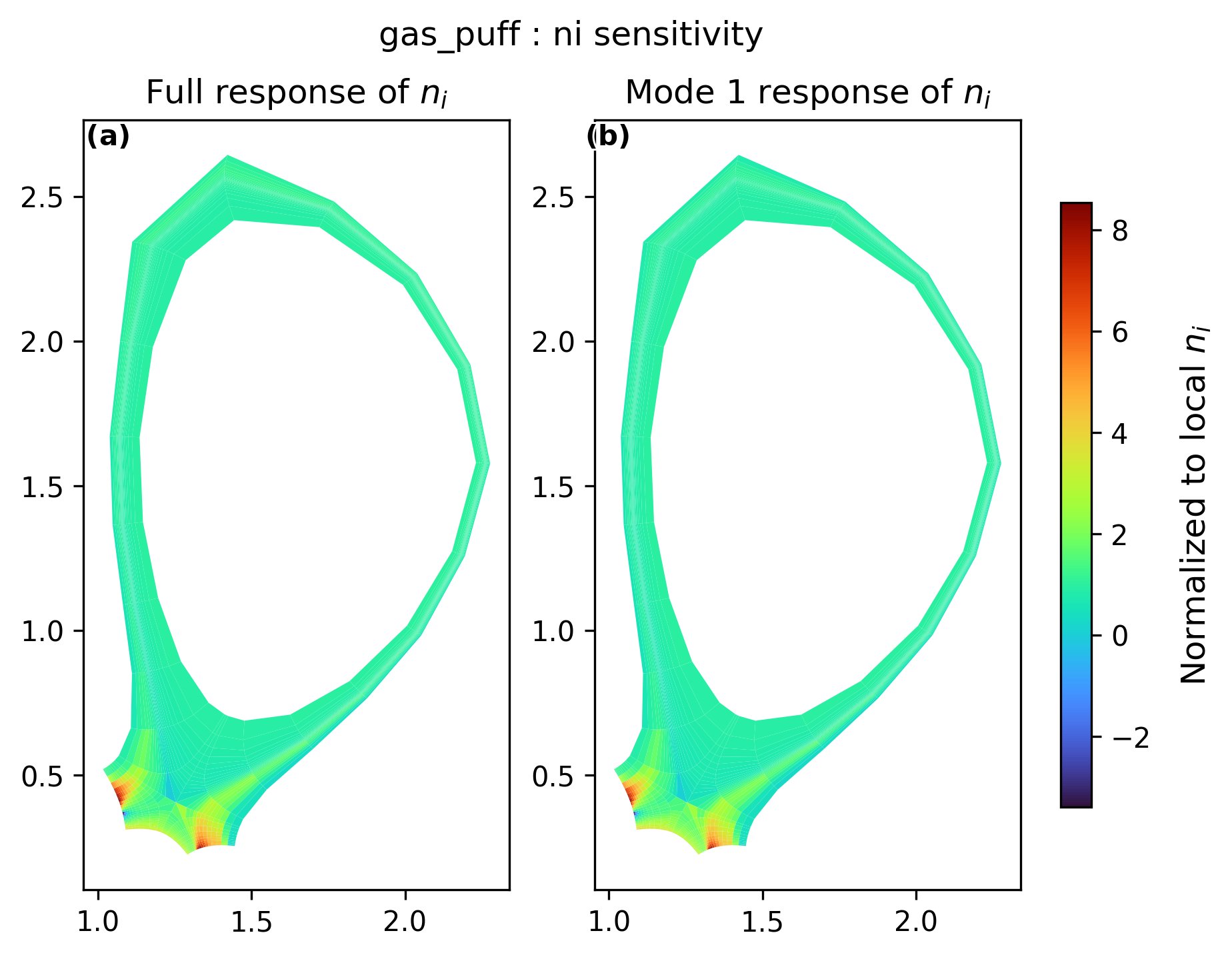}
 \hfill
 \includegraphics[width=0.373\linewidth]{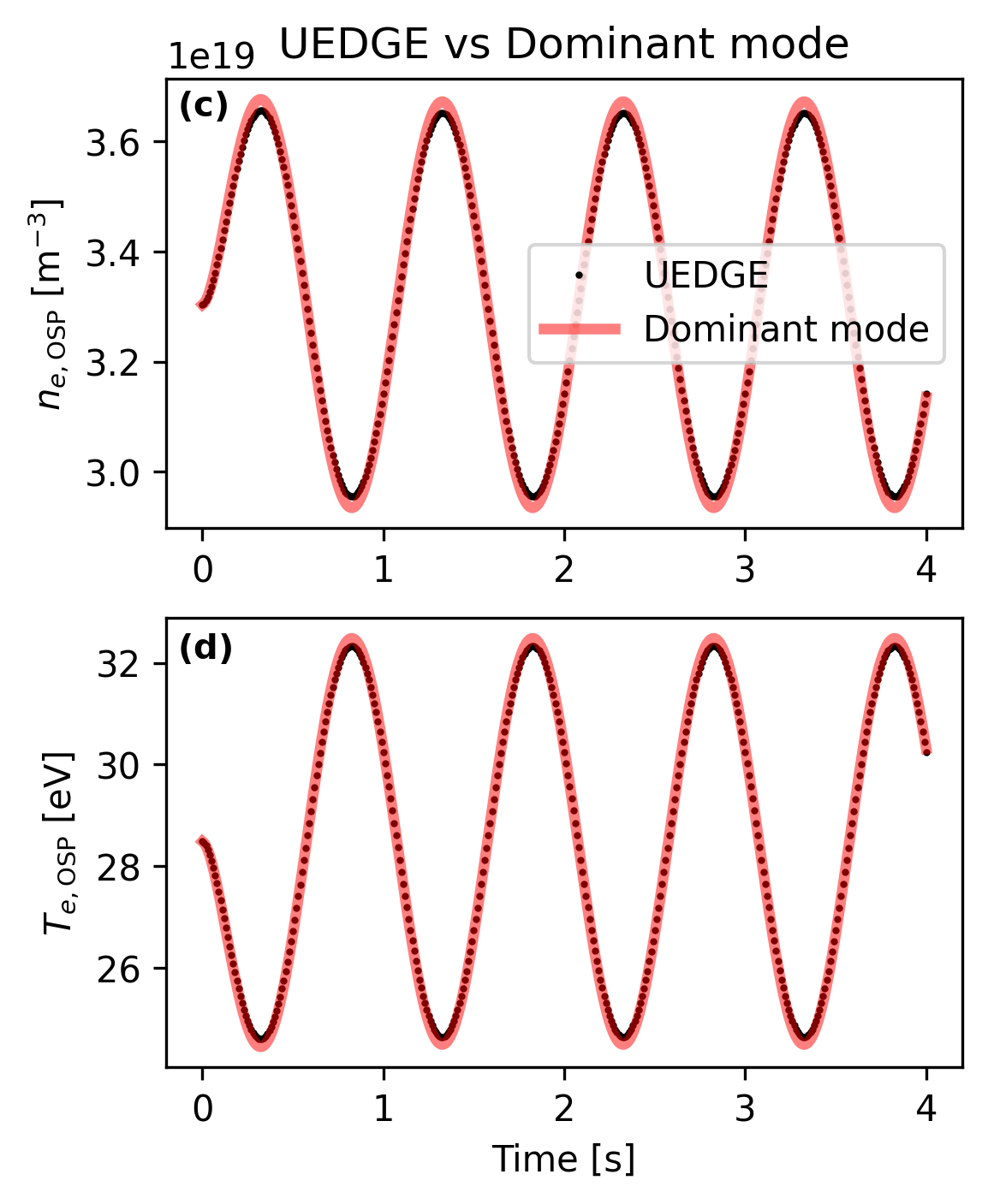}
 \caption{\textbf{An isolated Jacobian eigenmode governs the long-time
 response.} (a,b) Full linear ion-density response to gas puffing and its
 mode-1 reconstruction.  Here the plotted response is the equilibrium
 sensitivity $(\theta_{g,0}/n_{i,0})(\partial n_i/\partial\theta_g)_0
 = (\partial\ln n_i/\partial\ln\theta_g)_0$, where $\theta_g$ is the
 gas-puff rate and the subscript 0 denotes the reference equilibrium.
 (c,d) Outer-strike-point electron density and
 temperature under sinusoidal gas-puff forcing: full nonlinear model and
 one-mode prediction.}
 \label{fig:mode}
\end{figure}

\paragraph{Model and \coauthorrev{full-state} dominant mode} We analyze the full configured nonlinear, Braginskii-based~\cite{Braginskii1965}, two-dimensional UEDGE edge-transport model~\cite{Tom92}, with state $\bm U=(n_i,n_n,u_{\parallel i},u_{\parallel n},T_e,T_i)^T(x,y)$.  Its equations retain parallel and cross-field transport, ion--neutral atomic processes, fixed-fraction carbon-impurity radiation, momentum and energy evolution, sheath coupling, recycling, pumping, and the associated boundary conditions.  Eigenanalysis linearizes this complete system and finite-amplitude tests advance the same nonlinear residual; no reduced physical closure is imposed.  Cross-field drifts and self-consistent evolution of multiple impurity charge states are not included; although they may modify quantitative profiles and relaxation rates, we expect the particle-inventory-governed fast--slow organization identified here to persist.  On the $40\times24$ grid, six variables per cell and one guard-cell layer give $n=(n_x+2)(n_y+2)n_\mathrm{var}=6552$ coupled variables, comprising 5712 differential equations and 840 algebraic boundary conditions.  The discretized equations have descriptor form~\cite{Brenan1996}
\begin{equation}
 M(\bm U)\dot{\bm U}=\bm R(\bm U,\bm\theta),
 \label{eq:full_main}
\end{equation}
where $M(\bm U)$ is the descriptor mass matrix, whose zero rows correspond to algebraic constraints, $\bm R$ is the full discretized residual, and $\bm\theta$ contains actuators and control parameters.  At a steady state, let $J_\mathrm{full}=(\partial\bm R/\partial\bm U)_0$ and $B=(\partial\bm R/\partial\bm\theta)_0$.  Partitioning $\delta\bm U=(\delta\bm U_d,\delta\bm U_a)^T$ into differential and algebraic components gives
\begin{equation*}
 \begin{bmatrix}M_d&0\\0&0\end{bmatrix}
 \begin{bmatrix}\delta\dot{\bm U}_d\\\delta\dot{\bm U}_a\end{bmatrix}
 =
 \underbrace{\begin{bmatrix}J_{dd}&J_{da}\\J_{ad}&J_{aa}\end{bmatrix}}_{J_\mathrm{full}}
 \begin{bmatrix}\delta\bm U_d\\\delta\bm U_a\end{bmatrix}
 +\begin{bmatrix}B_d\\B_a\end{bmatrix}\delta\bm\theta.
\end{equation*}
For the unforced eigenproblem, $\delta\bm\theta=0$, the zero-mass algebraic row gives $\delta\bm U_a=-J_{aa}^{-1}J_{ad}\delta\bm U_d$.  Eliminating these constrained variables through a Schur complement~\cite{Zhang2005} gives
\begin{equation}
 K_\mathrm{full}=M_d^{-1}(J_{dd}-J_{da}J_{aa}^{-1}J_{ad}),
 \label{eq:schur_main}
\end{equation}
Thus $K_\mathrm{full}$ is the algebraically reduced dynamical Jacobian that governs the differential-state evolution; it is a reduction of the full Jacobian, not a reduced physical model.  Algebraic perturbations are reconstructed from the relation above.  We then solve
\begin{equation}
 K_\mathrm{full}\bm v_k=\lambda_k\bm v_k .
 \label{eq:eig}
\end{equation}
We repeat this linearization for attached, detachment-onset, and detached equilibria.  In every state examined, one stable eigenvalue remains isolated from the faster spectrum and its mode dominates the response to particle-relevant actuators (e.g. gas-puff rate, recycling coefficient, pump albedo, or core-interface particle flux).  Figures~\ref{fig:eigenvalues} and~\ref{fig:mode} show the representative attached equilibrium, for which $\lambda_1=-12.07266~\mathrm{s}^{-1}$, $\tau_1=82.8318$ ms, and the spectral separation is roughly an order of magnitude.  This mode accounts for more than 90\% of the linear gas-puff response and reproduces both the two-dimensional response and strike-point time traces; the other leading modes decay within a few milliseconds, establishing a clear separation between the long-time response and faster transients.

The total ion-plus-neutral inventory is $N=\bm q^T\bm U=\sum_{x,y}V(n_i+n_n)$.  For the modal expansion $\delta\bm U=\sum_k a_k\bm v_k$, its perturbation is
\begin{equation}
 \delta N=\sum_k a_k\bm q^T\bm v_k\simeq a_1\bm q^T\bm v_1.
 \label{eq:N_projection_main}
\end{equation}
We evaluate $\bm q^T\bm v_k$ for all computed modes and find the contributions from $k\ge2$ negligible: the dominant mode carries nearly all of the inventory response to gas-puff rate, recycling coefficient, pump albedo, and core-interface particle flux (Appendix A).  This is not assumed for input-power perturbations, which change the fast energy balance rather than moving primarily along a fixed-$\bm p$ inventory family.  Normalizing the dominant eigenvector by inventory,
\begin{equation}
 \bm t_\mathrm{full}=\frac{\bm v_1}{\bm q^T\bm v_1},
 \qquad \bm q^T\bm t_\mathrm{full}=1,
 \label{eq:tfull}
\end{equation}
gives $a_1\simeq\delta N/(\bm q^T\bm v_1)$ and hence the local direction $d\bm U/dN\simeq\bm t_\mathrm{full}$.  The long-time response therefore reduces locally to a decay rate and an inventory-parameterized direction.  This rate--direction pair provides the linear structure underlying a spatially coherent, approximately first-order response: different diagnostics share the same temporal pole, while their amplitudes and signs are set by the dominant eigenvector.  The following two sections identify the distinct physical origins of the rate and direction.

\begin{figure}
 \centering
 \includegraphics[width=0.7\linewidth]{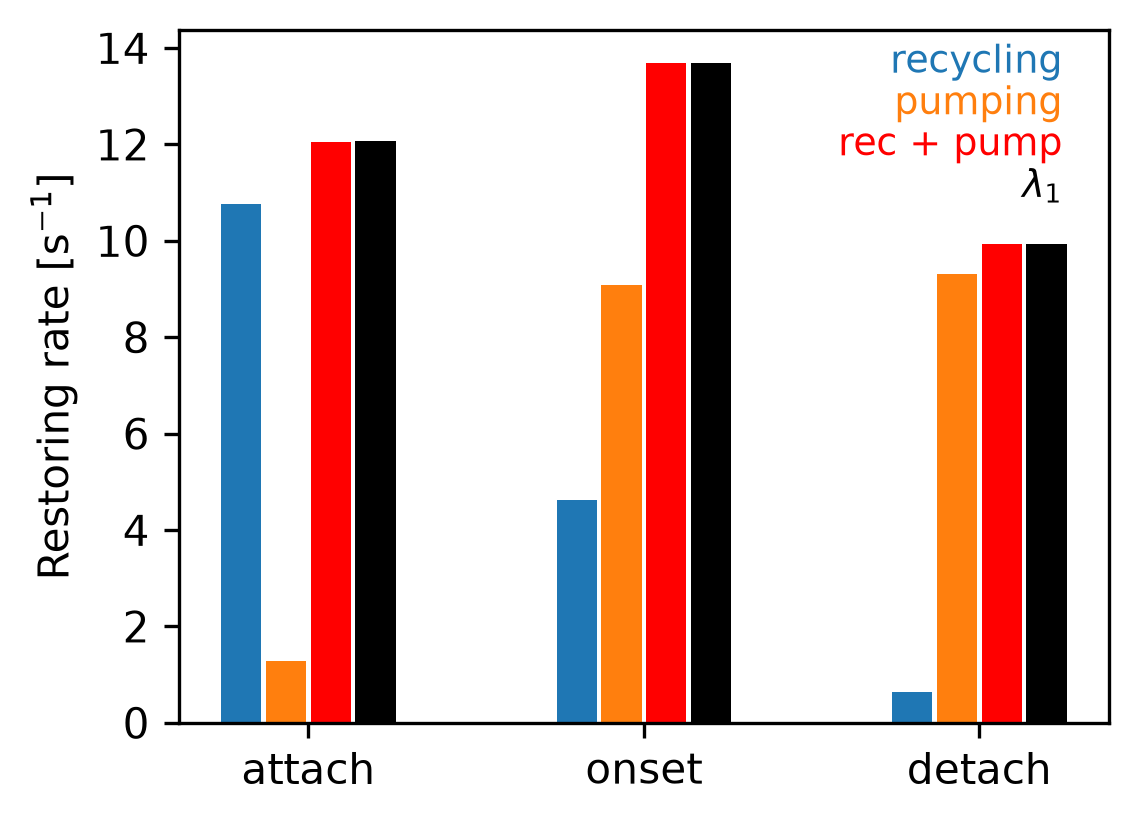}
 \caption{\textbf{Boundary particle loss accounts for the dominant
 eigenvalue.} Derivatives of incomplete-recycling loss (blue), pumping
 (orange), and their sum (red), compared with $|\lambda_1|$ (black).  The sum
 agrees within 0.3\%; the dominant term shifts from recycling loss when
 attached to pumping when detached.}
 \label{fig:loss}
\end{figure}

\paragraph{Boundary particle loss sets the slow rate} Summing the ion and neutral continuity equations cancels internal transport and ionization--recombination exchange, leaving
\begin{equation}
 \dot N=\Gamma_\mathrm{src}(\bm\theta)-\Gamma_\mathrm{loss}(\bm U),\quad
 \Gamma_\mathrm{loss}=\Gamma_\mathrm{rec\,loss}+\Gamma_\mathrm{pump}.
 \label{eq:balance}
\end{equation}
Here $\Gamma_\mathrm{src}$ comprises the imposed gas-puff and core-interface
particle sources, $\Gamma_\mathrm{rec\,loss}$ is the fraction of target ion
outflow not returned to the domain as recycled neutrals, and
$\Gamma_\mathrm{pump}$ is the net neutral flux absorbed at pumping boundaries
rather than reflected according to the pump albedo.  Both loss terms are
positive when particles leave the modeled plasma--neutral inventory.
Because the imposed particle source is state independent and the dominant mode carries nearly all of the inventory response, linearization along $\bm t_\mathrm{full}$ gives
\begin{equation}
 \delta\dot N=-\frac{d\Gamma_{\mathrm{loss}}}{dN}\delta N,
 \qquad
 \frac{d\Gamma_{\mathrm{loss}}}{dN}
 \simeq\nabla_{\bm{U}}\Gamma_{\mathrm{loss}}\cdot \bm{t}_\mathrm{full}.
 \label{eq:loss_slope}
\end{equation}
Thus particle balance timescale $\tau_\mathrm{loss}=(d\Gamma_\mathrm{loss}/dN)^{-1}$.  We evaluate the derivative directly, without fitting a transient, by perturbing the state along $\bm t_\mathrm{full}$ and differencing the pumping and incomplete-recycling fluxes returned by the solver.  Across attached, detachment-onset, and detached states, the summed derivative agrees with the dominant Jacobian eigenvalue to within 0.3\% in every regime [Fig.~\ref{fig:loss}; Appendix B].  This direct quantitative identification demonstrates that boundary particle loss sets the dominant eigenvalue: $\tau_1$ is the total-inventory relaxation time, not a local transport or thermal time.  The rate is determined by the incremental slope $d\Gamma_\mathrm{loss}/dN$, not the magnitude of the particle throughput $\Gamma_\mathrm{loss}$; large incident and recycled fluxes may nearly cancel and still relax $N$ slowly.  The leading contribution shifts from incomplete recycling (89.3\%) in the attached state to pumping (93.6\%) in the detached state, while their sum continues to reproduce the eigenvalue.

\begin{figure}
 \centering
 \includegraphics[width=0.8\linewidth]{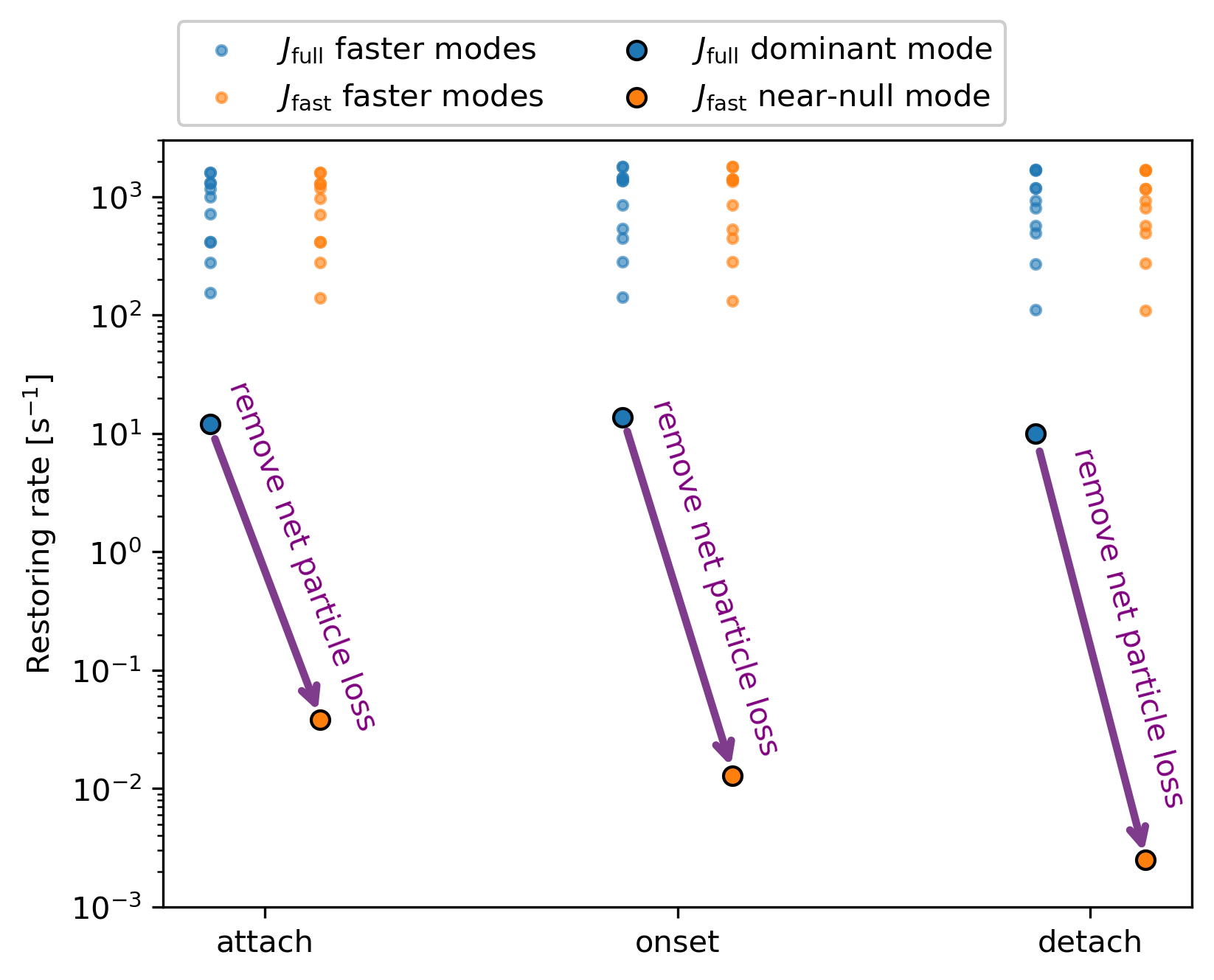}
 \caption{\textbf{Fast particle-conserving physics selects the slow-manifold
 direction.} Removing incomplete-recycling and pumping loss produces a
 near-null mode while the fast spectrum remains separated.  In the attached
 state, $\cos(\bm t_\mathrm{fast},\bm t_\mathrm{full})=0.99537$; fast
 redistribution cancels the transverse distortion from localized loss.}
 \label{fig:fastslow}
\end{figure}

\paragraph{Fast particle-conserving physics selects the mode direction} To identify the origin of the eigenvector independently of its eigenvalue, we split the residual into particle-conserving and net-loss parts,
\begin{equation}
 \begin{aligned}
 \bm{R}_\mathrm{full}(\bm{U})&=\bm{R}_\mathrm{fast}(\bm{U})+\bm{R}_\mathrm{loss}(\bm{U}),\\
 \bm{R}_\mathrm{loss}&=\bm{R}_{\mathrm{rec\,loss}}+\bm{R}_{\mathrm{pump}}.
 \end{aligned}
 \label{eq:residual_decomposition}
\end{equation}
$\bm R_\mathrm{loss}$ is the right-hand-side (RHS) residual for incomplete recycling and pumping while all of the rest processes: parallel and cross-field transport, atomic processes, sheath boundary conditions remains in $\bm R_\mathrm{fast}$. Differentiation gives the corresponding reduced-operator split
\begin{equation}
 K_\mathrm{full}=K_\mathrm{fast} + K_\mathrm{loss},
 \label{eq:decomposition}
\end{equation}
where $K_\mathrm{loss}$ is a sparse boundary correction and $K_\mathrm{fast}=K_\mathrm{full}-K_\mathrm{loss}$.  In the attached case, removing $K_\mathrm{loss}$ shifts $\lambda_1=-12.0727~\mathrm{s}^{-1}$ to $\lambda_\mathrm{fast}=-0.03840~\mathrm{s}^{-1}$, eliminating 99.68\% of the decay rate; the next fast eigenvalue is $-140.53~\mathrm{s}^{-1}$, so the near-null direction is separated from the transverse fast subspace by a factor $3.66\times10^3$.  Analogous near-null modes occur at onset and in detachment [Fig.~\ref{fig:fastslow}].  Let $\bm t_\mathrm{fast}$ denote the inventory-normalized near-null eigenvector.  In the attached state,
\begin{equation}
 \cos(\bm{t}_\mathrm{fast},\bm{t}_\mathrm{full})=0.99537,
 \label{eq:alignment}
\end{equation}
an angle of $5.5^\circ$, with field-by-field similarities of 0.9955--0.9998.  Because $\bm t_\mathrm{fast}$ is computed independently of $K_\mathrm{loss}$ and $\bm t_\mathrm{full}$, this alignment shows that the full slow direction is selected by the fast particle-conserving dynamics.  Spatially, boundary-localized $K_\mathrm{loss}$ would distort the global profile, while the exact relation $P_\perp K_\mathrm{fast}\bm t_\mathrm{full}=-P_\perp K_\mathrm{loss}\bm t_\mathrm{full}$ shows that fast particle-conserving processes---including parallel and cross-field transport, atomic reactions, sheath coupling, and conservative recycling---remove that transverse distortion. $P_\perp$ projector definitions and inventory-changing components are given in Appendix C.  Net loss therefore lifts the fast-selected near-null direction into a slowly decaying mode without setting its geometry.

\paragraph{Nonlinear slow-manifold evidence} The preceding results imply a local slow-manifold picture and identify the total particle inventory $N$ as its natural slow coordinate.  At each fixed $N$, fast particle-conserving processes rapidly establish a quasi-steady profile; weak net loss then changes $N$ and moves the state along the family
\begin{equation}
 \bm{U}\simeq\bm{\mathcal F}(N;\bm{p}),
 \label{eq:manifold}
\end{equation}
where $\bm p$ fixes the fast balance and $\partial\bm{\mathcal F}/\partial N\simeq\bm t_\mathrm{full}\simeq\bm t_\mathrm{fast}$ locally.  The spectral gap supplies transverse attraction, while Eq.~\eqref{eq:loss_slope} supplies motion along the manifold.  This organization is similar to geometric singular perturbation theory, in which normal attraction supports the persistence of a slow manifold under weak perturbations~\cite{Fenichel1979,Jones1995,Kuehn2015}; here, the fast--slow structure is identified directly from the full configured dynamics rather than assumed through an explicit asymptotic parameter.  For a finite range of $N$, let $\bm t(\bm U)=\partial\bm{\mathcal F}/\partial N$, $\bm q^T\bm t=1$, and $g=dN/dt$.  Motion exactly confined to the manifold would obey
\begin{equation}
 \bm R_\mathrm{full}(\bm U)-M(\bm U)\bm t(\bm U)g=0,
 \qquad \bm q^T\bm U=N_*.
 \label{eq:invariance_main}
\end{equation}
This invariance condition is distinct from the physical residual split in Eq.~\eqref{eq:residual_decomposition}: it requires only that the residual have no component transverse to the manifold.

\begin{figure}
 \centering
 \includegraphics[width=0.98\linewidth]{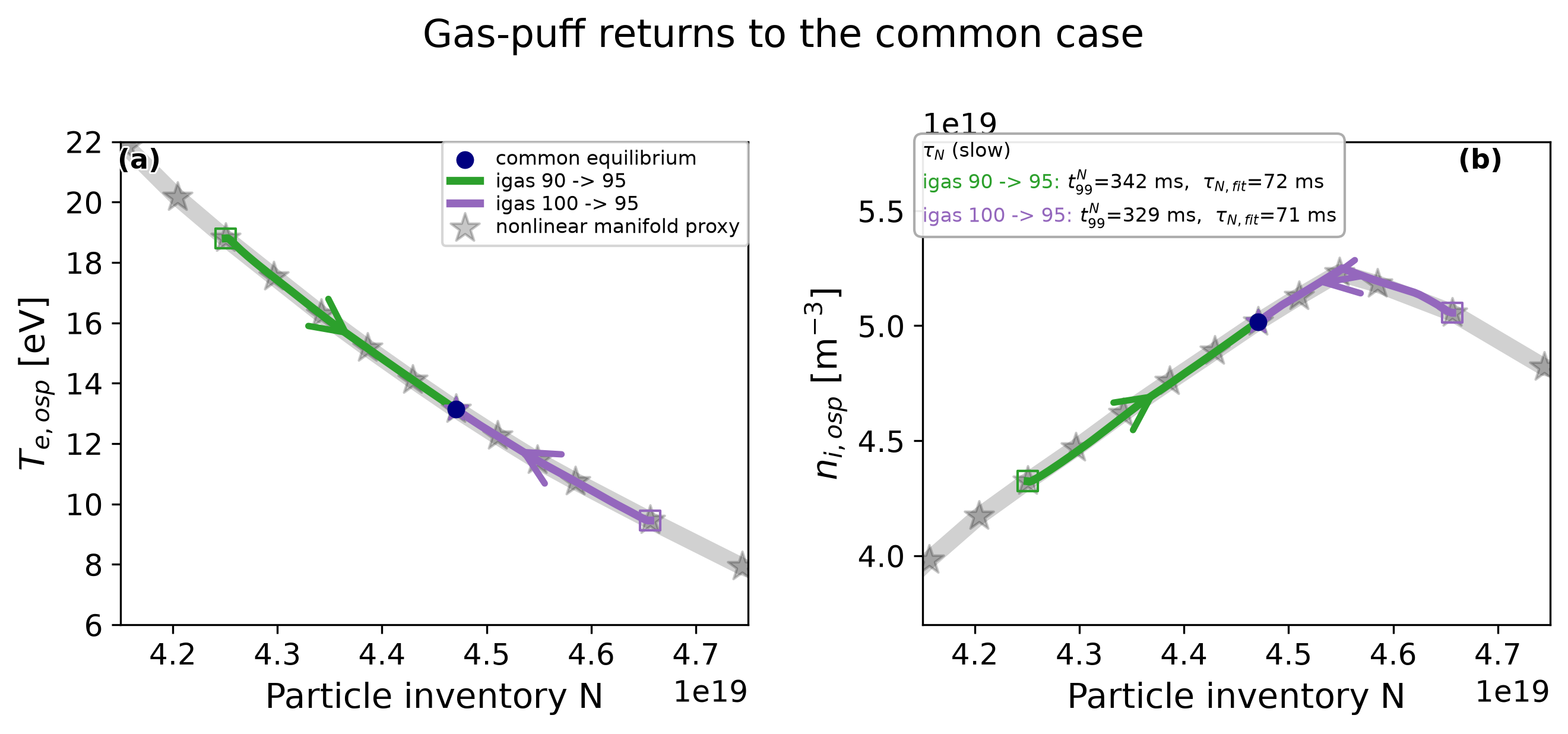}\\[2pt]
 \includegraphics[width=0.98\linewidth]{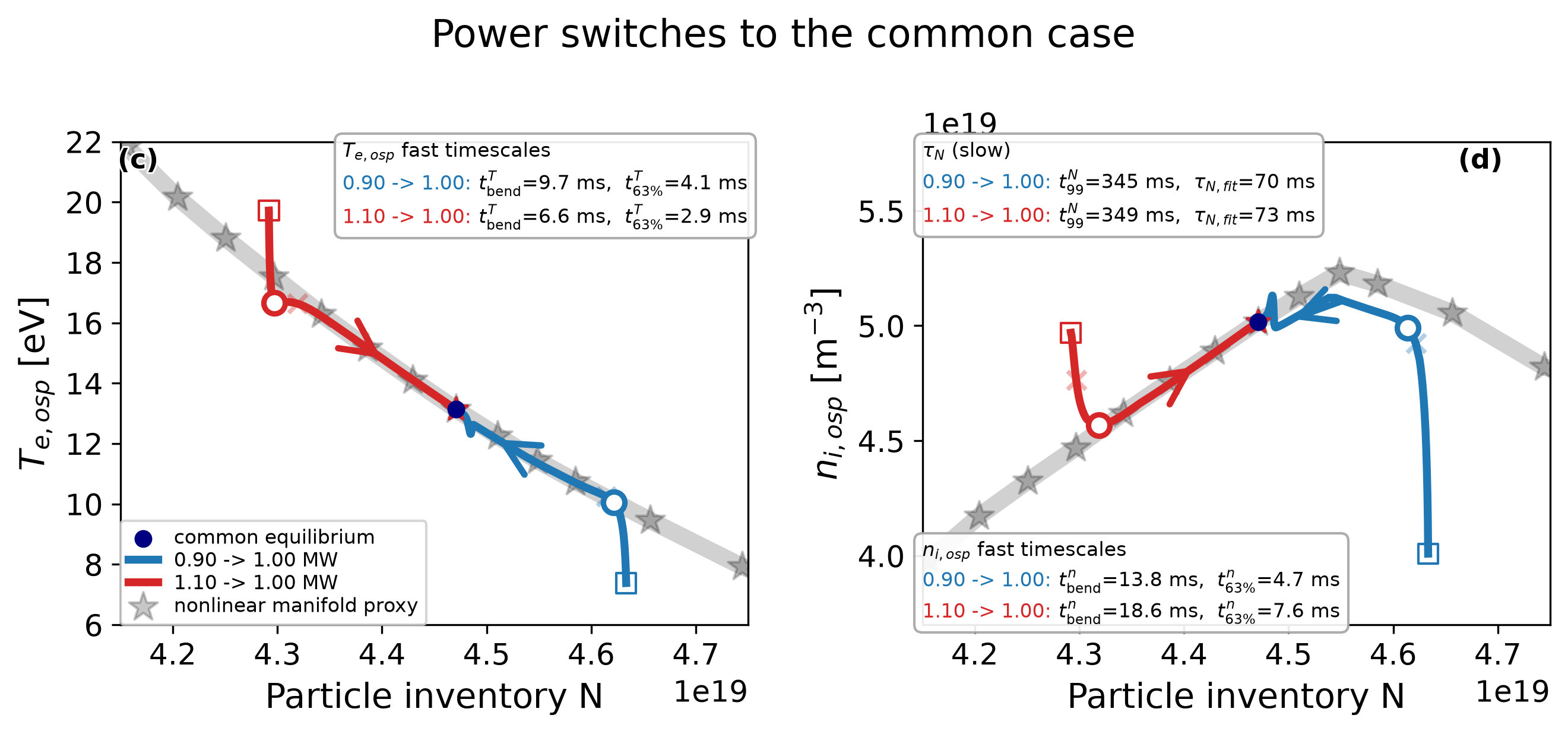}
 \caption{\textbf{Nonlinear trajectories are attracted to the slow manifold.}
 The nonlinear manifold proxy is constructed from converged steady-state gas-puff scans. Gas-puff switches move along it in the $T_{e,\mathrm{OSP}}$ and
 $n_{i,\mathrm{OSP}}$ projections (a,b).  Input-power switches (c,d) approach
 it within 3--10 ms and then relax along it in 70--88 ms.  Circle/cross and
 diamond markers give the fast and slow $1/e$ times, respectively.  The kink
 in (d) is a $40\times24$-grid artifact absent at $64\times30$
 (Fig.~\ref{fig:kink}).}
 \label{fig:nonlinear}
\end{figure}

\begin{figure}[t]
 \centering
 \includegraphics[width=\linewidth]{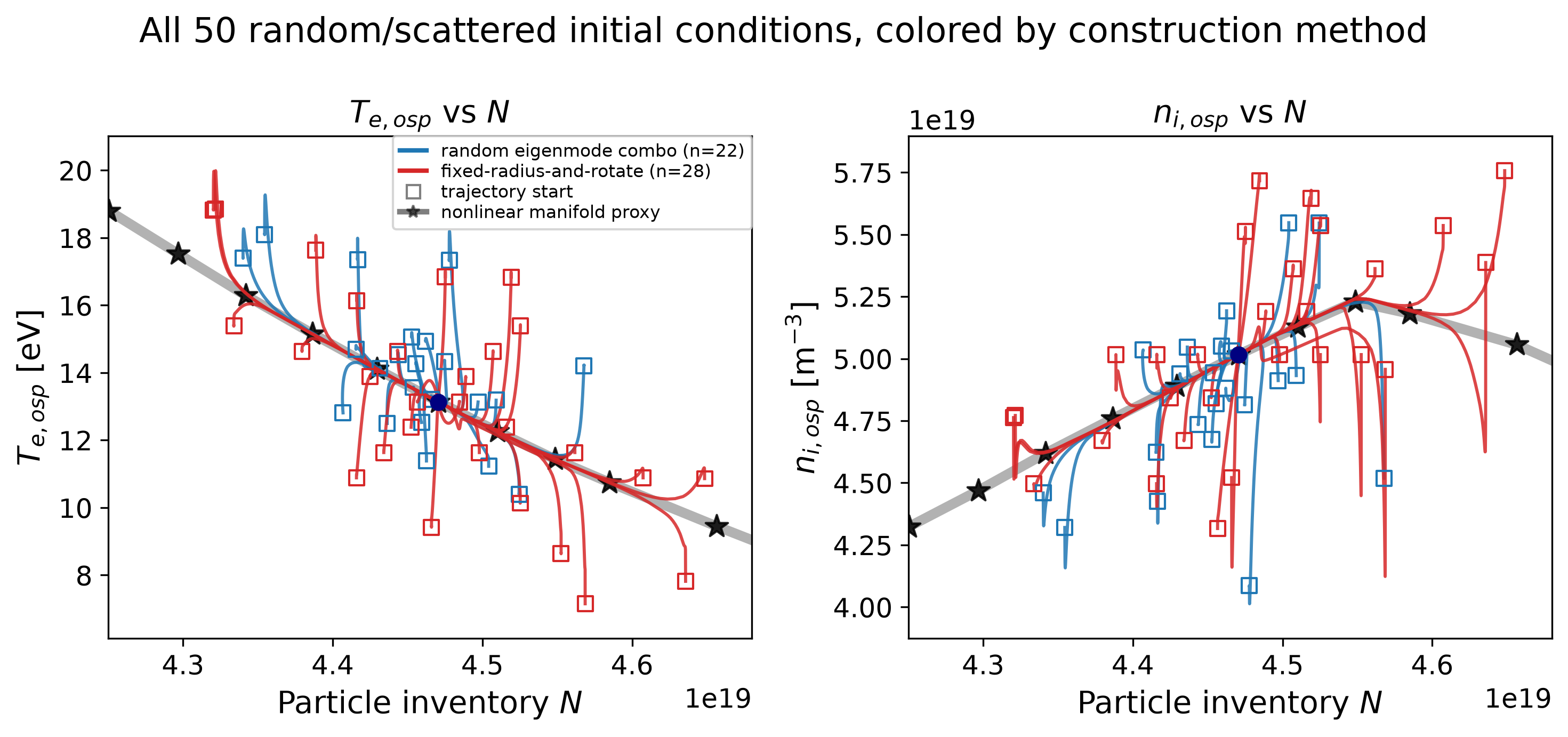}
 \caption{Fifty non-actuator-aligned trajectories approach the same slow
 manifold: 22 random eigenmode combinations and 28 fixed-radius rotated
 displacements, overlaid on the nonlinear manifold proxy (gray) constructed from a converged steady-state gas-puff scan.}
 \label{fig:randomic}
\end{figure}

Except at the single point where $g=0$, states satisfying Eq.~\eqref{eq:invariance_main} are not steady states and so cannot be reached with the standard UEDGE steady-state solver (Appendix D); we instead use a steady-state gas-puff scan as an empirical proxy for the nonlinear manifold (labeled ``nonlinear manifold proxy'' in Figs.~\ref{fig:nonlinear}, \ref{fig:randomic}, and~\ref{fig:kink}).  Changing the gas-puff rate creates a new particle-balance point that the steady-state solver can reach, while Eq.~\eqref{eq:N_projection_main} shows that gas puff predominantly moves the state along the local manifold tangent and produces little transverse displacement.  The equilibria from the gas-puff scan therefore continue to trace the slow manifold rather than depart from it: near the common state, the slope of their $n_{i,\mathrm{OSP}}$-versus-$N$ projection is set by the corresponding projection of $\bm t_\mathrm{full}$; farther away, the nonlinear dependence of $n_{i,\mathrm{OSP}}$ on $N$ reveals the curvature of the manifold beyond this local linear approximation.

Time-dependent switches test this manifold picture dynamically.  Switching neighboring gas-puff equilibria to the common gas-puff rate produces motion along the slow manifold without a distinct fast stage [Fig.~\ref{fig:nonlinear}(a,b)]: gas puff changes the slow coordinate $N$ but only weakly perturbs the transverse fast balance.  In contrast, an input-power switch changes $\bm p$ and displaces the state from the final-input-power manifold.  For switches in total input power from 0.9 or 1.1 MW to 1.0 MW, split equally between the electron and ion energy channels, trajectories approach this manifold within approximately 3--4 ms in the $T_{e,\mathrm{OSP}}$ projection and 6--10 ms in the $n_{i,\mathrm{OSP}}$ projection, then relax along it in 70--88 ms [Fig.~\ref{fig:nonlinear}(c,d)].  The fitted slow timescales are 7--12\% above the case-by-case linear predictions, consistent with finite-amplitude excursions whose tails approach the local manifold tangent.

Because gas-puff and input-power switches sample only a few actuator-selected directions, we also initialize and evolve fifty trajectories from states that no physical actuator directly produces.  Twenty-two are random combinations of leading eigenmodes; twenty-eight are fixed-radius rotations in the $(T_{e,\mathrm{OSP}},n_{i,\mathrm{OSP}})$ plane.  Across the tested amplitudes, they approach the same slow manifold with a median fast-to-slow separation of order $20\times$ [Fig.~\ref{fig:randomic}].  Together with the finite-range gas-puff scan and trajectories following input-power switches, the convergence of these non-actuator-aligned trajectories onto the same manifold demonstrates that the structure extends beyond the local eigenmode neighborhood to a nonlinear attracting slow manifold over the operating region investigated here.

\paragraph{Discussion} Two independent tests separate the manifold geometry
from its rate: across attached, detachment-onset, and detached states, the
boundary-loss slope reproduces the dominant eigenvalue within 0.3\%, while the
near-null fast eigenvector aligns with the full dominant eigenvector with
cosine similarity 0.995.  Thus fast particle-conserving physics selects the
manifold tangent and relaxes transverse perturbations, whereas incomplete
recycling and pumping set the inventory-relaxation rate.  The finite-amplitude
switches and generic initial conditions extend this local result by exposing
attraction to the nonlinear manifold.

\coauthorrev{The intrinsic inventory-relaxation times found here, of order
$10^{-1}\,\mathrm{s}$, are qualitatively consistent with exhaust-response times
inferred from system-identification studies in present tokamaks
\cite{vanberkel2026,derks2026,ceelen2026,schuster2023,winkel2026}.  A direct
numerical comparison is not expected because experimental estimates can also
include actuator-delivery and diagnostic-response times.  Nevertheless, the
model identifies a concrete plasma mechanism for the observed slow response:
relaxation of total particle inventory through the incremental boundary-loss
slope $d\Gamma_{\rm loss}/dN$.

This rate--geometry separation also yields a testable prediction.  Changes in
pumping or recycling that alter $d\Gamma_{\rm loss}/dN$ should modify the
dominant relaxation time according to Eq.~\eqref{eq:loss_slope}, while the
manifold tangent may remain approximately unchanged if the fast conservative
redistribution physics is not substantially altered.}

For the particle-relevant actuators studied here, $N$ is a single slow
coordinate at fixed background parameters $\bm p$.  Input power instead changes
$\bm p$ and exposes a fast transverse transient that a reduced model would need
an additional energy-related coordinate to resolve; after this transient, the
state again evolves primarily along the $N$-parameterized manifold.  The
separation is physical: boundary particle loss sets the slow rate, fast
particle-conserving processes select the local direction, and input-power
switches reveal the additional transverse coordinate.
\coauthorrev{Independent impurity injection introduces an additional evolving species inventory and may therefore generate an additional slow coordinate or relaxation mode.  Determining whether the resulting dynamics remain effectively one dimensional is an important extension of the present analysis.  Modified transport, cross-field drifts, and different divertor geometries may likewise alter the manifold structure and remain to be tested.}

Preliminary time-dependent calculations with SOLPS-ITER (time-dependent B2.5 coupled to quasi-steady-state EIRENE) and Hermes-3 exhibit the same qualitative fast--slow separation found here: following particle-relevant perturbations, profiles undergo rapid spatial redistribution and then evolve much more slowly with the particle inventory.  Because these codes differ from UEDGE in their numerical implementations and in important elements of their physical models, the recurrence of this two-stage response indicates that the slow-manifold organization is not peculiar to one code or discretization, but may be a general property of edge-plasma transport systems with fast particle-conserving redistribution and slower net particle loss.  A quantitative cross-code comparison of the manifold geometry, spectral separation, and inventory-relaxation rate is left for future work.

More broadly, the results provide a physical basis for why high-dimensional edge-plasma simulations and measurements can display approximately first-order responses.  Rapid conservative redistribution suppresses most independent profile degrees of freedom, leaving weak boundary loss to govern the dominant long-time motion.  A similar organization may occur in other open transport systems in which fast internal processes conserve an extensive quantity while weak, state-dependent boundary terms relax it.

\begin{acknowledgments}
\section*{Acknowledgments}
This work was performed under the auspices of the U.S. Department of Energy by Lawrence Livermore National Laboratory under Contract DE-AC52-07NA27344 (LLNL-JRNL-2024108) and supported by the U.S. Department of Energy, Office of
Fusion Energy Sciences, using the DIII-D National Fusion Facility, a DOE Office of
Science user facility, under Award(s) DE-FC02-04ER54698.
\end{acknowledgments}

\appendix
\section*{Appendix}
\paragraph{Appendix A: Modal inventory projection} The inventory vector used in Eqs.~\eqref{eq:N_projection_main} and~\eqref{eq:tfull} has the six-field layout $\bm q=(V,V,0,0,0,0)^T(x,y)$, with cell volume $V(x,y)$ in the ion- and neutral-density entries and zeros elsewhere.  Algebraic components are reconstructed before projection.  We evaluate $\bm q^T\bm v_k$ for every resolved mode and the corresponding forced modal contributions for gas-puff rate, recycling coefficient, pump albedo, and core-interface particle flux.  The normalization $\bm q^T\bm t_\mathrm{full}=1$ fixes the eigenvector amplitude and sign and gives $\bm t_\mathrm{full}$ the units of $d\bm U/dN$.

\paragraph{Appendix B: Boundary-loss evaluation} Each loss contribution is evaluated without fitting a transient, using
\begin{equation}
 \bm U_\pm=\bm U_0\pm\Delta N\bm t_\mathrm{full},\qquad
 \frac{d\Gamma_p}{dN}\simeq\frac{\Gamma_p(\bm U_+)-\Gamma_p(\bm U_-)}{2\Delta N},
 \label{eq:finite_difference}
\end{equation}
where $p\in\{\mathrm{rec\,loss},\mathrm{pump}\}$.  Results are insensitive to $\Delta N/N_0<3\times10^{-3}$.  Table~\ref{tab:loss} gives the rate agreement across regimes.
\begin{table}[!ht]
\caption{Dominant decay rate and boundary-loss derivative (rates in $\mathrm{s}^{-1}$).}
\label{tab:loss}
\begin{ruledtabular}
\begin{tabular}{lcccc}
State & $\tau_1$ (ms) & $|\lambda_1|$ & $d\Gamma_{\rm loss}/dN$ & Error \\
\hline
Attached & 82.832 & 12.0727 & 12.0400 & $-0.27\%$ \\
Onset & 73.093 & 13.6812 & 13.6930 & $+0.086\%$ \\
Detached & 100.591 & 9.9412 & 9.9437 & $+0.025\%$ \\
\end{tabular}
\end{ruledtabular}
\end{table}

Incomplete recycling and pumping contribute, respectively, 10.7558 and $1.2842~\mathrm{s}^{-1}$ in the attached state; 4.6178 and $9.0752~\mathrm{s}^{-1}$ at onset; and 0.6353 and $9.3084~\mathrm{s}^{-1}$ in the detached state.  These component values underlie the fractions quoted in the main text.

\paragraph{Appendix C: Fast--loss operator decomposition} The loss Jacobian contains only state-dependent incomplete-recycling and pumping residuals and is localized at the corresponding boundaries.  Subtracting it from $K_\mathrm{full}$ leaves transport, atomic physics, sheath coupling, momentum and energy equations, and perfect recycling in $K_\mathrm{fast}$.  Inventory-changing and transverse actions are separated using
\begin{equation}
 P_\parallel\bm x=\bm t_\mathrm{full}(\bm q^T\bm x),\qquad P_\perp=I-P_\parallel.
\end{equation}
Applying $P_\perp$ to the full eigenvalue equation and using $P_\perp\bm t_\mathrm{full}=0$ gives the identity quoted in the main text; its residual is $4\times10^{-7}$ relative to either side.  The complementary inventory projections provide a magnitude check: in the attached state, $\bm q^TK_\mathrm{loss}\bm t_\mathrm{full}=-12.0400~\mathrm{s}^{-1}$ and $\bm q^TK_\mathrm{fast}\bm t_\mathrm{full}=-0.0326~\mathrm{s}^{-1}$, the latter comparable to the near-null fast eigenvalue.

\paragraph{Appendix D: Nonlinear construction and trajectory tests} At fixed controls, only the point with $g=dN/dt=0$ is a UEDGE steady state; every other point on the same manifold has $g\neq0$ and drifts along it as $N$ evolves, so the standard UEDGE steady-state capability, which enforces $\bm R_\mathrm{full}=0$ and returns only particle-balance fixed points, cannot be used directly to trace the manifold.  We attempted to trace these drifting states directly by solving Eq.~\eqref{eq:invariance_main} for both the state and the drift rate $g$ using an augmented Newton solve, with a fixed-inventory constraint removing the near-null freedom~\cite{Keller1977}.  The first continuation step is locally consistent: its tangent has cosine 0.99996 with $\bm t_\mathrm{full}$ and its drift rate differs from $\lambda_1$ by 0.03\%.  The solve then stalls and is not used as nonlinear evidence.  The gas-puff scan avoids this difficulty because each puff rate supplies a fixed particle-balance point, allowing UEDGE's full-Jacobian steady-state solver to be used directly, while the non-particle controls $\bm p$ are held constant.  Because puff forcing is weak in directions transverse to the slow manifold, these equilibria provide a finite-range proxy for $\bm{\mathcal F}(N;\bm p)$.

\begin{figure}[t]
 \centering
 \includegraphics[width=0.7\linewidth]{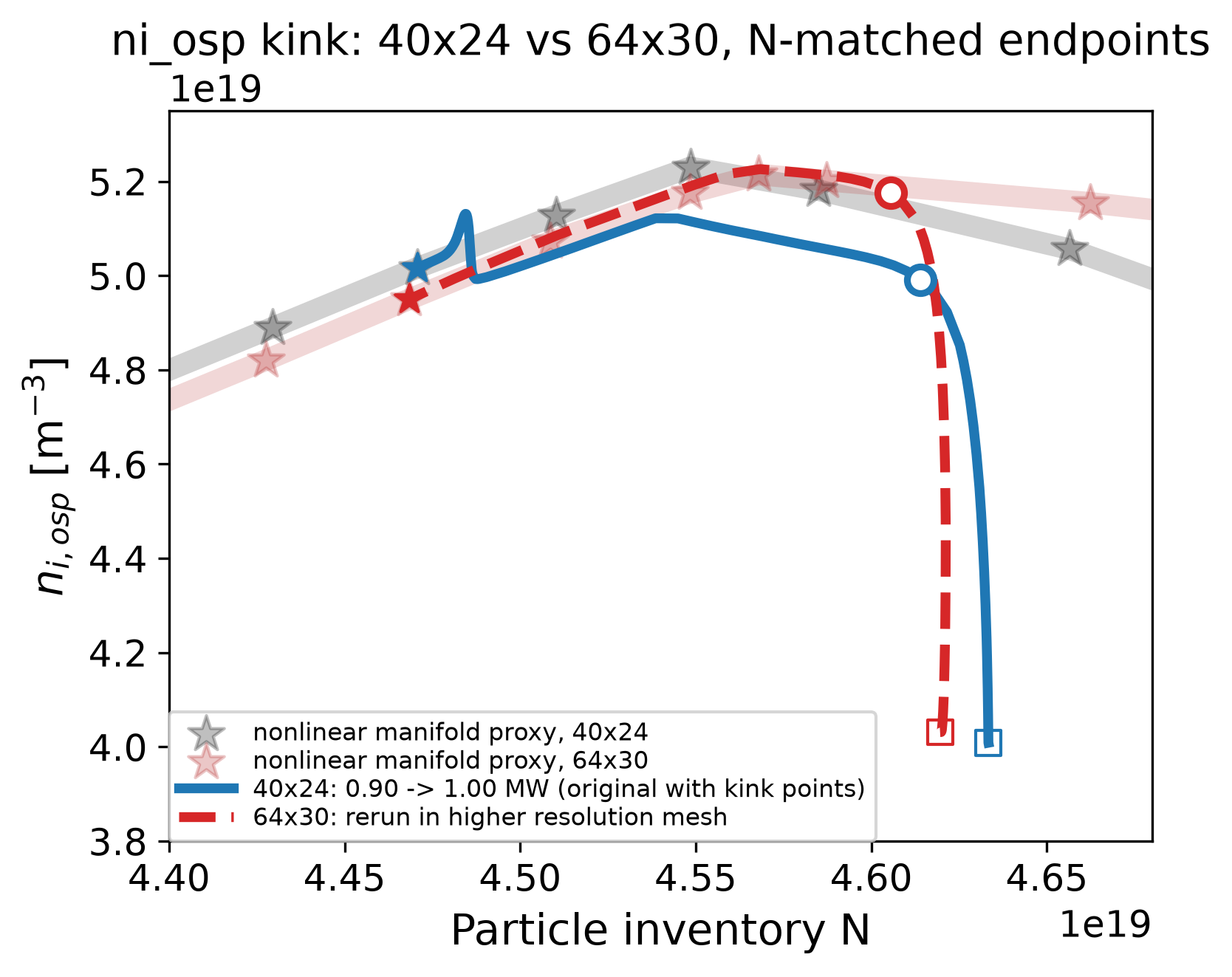}
 \caption{The $n_{i,\mathrm{OSP}}$ kink at $40\times24$ resolution (blue) disappears at $64\times30$ resolution (red dashed); stars show nonlinear manifold proxies constructed from converged steady-state gas-puff scans at each resolution.}
 \label{fig:kink}
\end{figure}

For the input-power switch tests, total powers of 0.9, 1.0, and 1.1 MW correspond to equal electron and ion inputs of 0.45, 0.50, and 0.55 MW.  The two switches ending at 1.0 MW have $\tau_1=65.40$ ms; reverse switches ending at 0.9 and 1.1 MW have $\tau_1=67.21$ and 79.90 ms, against which the main-text 7--12\% offsets are computed case by case.  99\% settling requires 4.6--4.9 fitted time constants.  The kink in Fig.~\ref{fig:nonlinear}(d) disappears on the finer mesh (Fig.~\ref{fig:kink}), confirming a grid-resolution artifact.

\bibliography{slow_manifold}

\end{document}